\documentclass[12pt]{article}
\usepackage[a4paper,margin=1in]{geometry}
\usepackage[T1]{fontenc}
\usepackage[utf8]{inputenc}
\usepackage{amsmath,amssymb,amsthm,mathtools}
\usepackage{newtxtext,newtxmath}
\usepackage{microtype}
\usepackage{setspace}
\usepackage{etoolbox}
\usepackage{graphicx,needspace,enumitem,csquotes}
\usepackage{pgfplots}
\pgfplotsset{compat=1.18}
\usepackage[backend=biber,style=authoryear,sorting=nyt,natbib=true,maxcitenames=3,maxbibnames=99,giveninits=true,uniquename=init,doi=false,url=false,isbn=false,eprint=true]{biblatex}
\usepackage{hyperref}
\usepackage[nameinlink,capitalize,noabbrev]{cleveref}
\hypersetup{hidelinks,pdftitle={Selling Information with Social Learning},pdfauthor={Keita Kuwahara and Tohya Sugano}}
\setlist[itemize]{leftmargin=1.5em,itemsep=0.1em,topsep=0.2em}
\setlist[enumerate]{leftmargin=1.8em,itemsep=0.1em,topsep=0.2em}
\allowdisplaybreaks[2]
\numberwithin{equation}{section}
\newtheorem{theorem}{Theorem}
\newtheorem{proposition}{Proposition}
\newtheorem{lemma}{Lemma}
\theoremstyle{definition}
\newtheorem{definition}{Definition}
\newtheorem{example}{Example}
\AtBeginEnvironment{proof}{\Needspace{4\baselineskip}}
\AtBeginBibliography{\setstretch{1.0}\interlinepenalty=10000}
\newcommand{\E}{\mathbb E}

\newcommand{\1}{\mathbf 1}
\newcommand{\dd}{\mathrm d}
\newcommand{\thetabar}{\bar\theta}
\newcommand{\ubar}{\bar u}
\newcommand{\IC}{\textup{(IC)}}
\newcommand{\IR}{\textup{(IR)}}
\title{Selling Information with Social Learning\thanks{We thank Masato Eguchi, Michihiro Kandori, Takuto Kaneko, Fuhito Kojima, Sho Mikami, Bruno Strulovici, Kenji Utagawa, Yuichi Yamamoto, and participants at the Summer Workshop on Economic Theory (SWET) 2026 for helpful comments. All remaining errors are our own. This work was supported by JSPS KAKENHI Grant Numbers JP26KJ0921 and JP26KJ0926, and by JST ERATO Grant Number JPMJER2301, Japan.}}
\author{Keita Kuwahara\thanks{\raggedright Graduate School of Economics, The University of Tokyo. Email: \href{mailto:kuke0303@g.ecc.u-tokyo.ac.jp}{kuke0303@g.ecc.u-tokyo.ac.jp}} \and Tohya Sugano\thanks{\raggedright Graduate School of Economics, The University of Tokyo. Email: \href{mailto:sugano-tohya1011@g.ecc.u-tokyo.ac.jp}{sugano-tohya1011@g.ecc.u-tokyo.ac.jp}}}
\date{\today}

\begin{document}
\maketitle
\begin{abstract}
When buyers learn from earlier buyers' actions, selling information today can reduce demand tomorrow. To protect future demand, should a seller provide noisier information or serve fewer buyers? In our model, one buyer arrives each period and sees earlier buyers' actions. We show that, when the seller can commit to future offers, the optimal mechanism sells full information at a posted price that depends only on publicly observed actions. The seller thus serves fewer buyers but never adds noise. We also prove that, without commitment, every perfect Bayesian equilibrium yields the same revenue.
\end{abstract}

\clearpage
\section{Introduction}\label{sec:introduction}
Information can be sold repeatedly without being used up. Yet each sale can reduce future demand, because later buyers may learn from the actions of earlier buyers without paying for the information. A seller can respond by lowering the quality of her information or by limiting who receives it. We ask how the seller should respond to maximize revenue when information transactions are private but actions are observable. Suppose that buyers face the same decision problem and differ only in a privately known type that measures how much the decision matters to each of them. We show that the seller should then sell full information and use its price to limit who buys.

Seismic data illustrate how information leaks through actions. A geophysical company surveys an offshore area once and licenses the same data to many oil and gas firms \parencite[24]{TGS2025}. Licenses restrict sharing, and the company is not supposed to reveal who bought the data \parencite[178]{HendricksPorter2014}. Drilling by these firms, however, is visible. Suppose that a firm buys the data and drills its tract. A firm holding a neighboring tract sees the drilling and infers that oil is more likely in the area, without buying the data. \textcite{Lin2013} studies this information spillover between neighboring tracts, and \textcite{Hodgson2024} estimates that firms delay exploration to learn from competitors' wells. Our model keeps this learning from actions but fixes the order in which firms act, so they cannot delay strategically.

In this paper, a monopolist observes a fixed state and sells information about it to buyers who arrive one at a time. Each buyer makes one decision and leaves. Buyers' payoffs are scaled by their types, such as the size of an investment at risk. Each buyer observes earlier actions but not earlier offers, purchases, signals, or payments. We first allow the seller to commit, before she observes the state, to any dynamic mechanism, including mechanisms that use her private record of past transactions or communicate with buyers over several rounds. We then drop commitment to future offers but keep the information and payment promised in each transaction enforceable.

Our analysis starts from what later buyers learn from an action. Because buyers differ only in how much the decision matters to them, the same information leads every buyer to the same optimal action. A later buyer who sees an earlier buyer's action does not know what that buyer learned. His belief is an average of the beliefs that could have led to the action, and the action is optimal under each of them, so it is also optimal for him. By imitating the action, he obtains in expectation the same gain over acting uninformed as the earlier buyer, without paying for the information. The information itself is not used up, but its value to later buyers is. This remaining information value, the value of full information given past actions, works like a stock. \Cref{lem:accounting} shows that, before scaling by types, the expected fall in this stock equals the information value sold today, for every experiment and every mechanism.

\Cref{lem:accounting} makes maximal future revenue proportional to the remaining information value, so the seller's dynamic problem reduces to a sequence of one-period problems, one for each buyer (\Cref{subsec:dynamic}). In each of these problems, each unit of information value sold today lowers the stock by one unit in expectation and therefore costs a fixed amount of future revenue, whether the information is precise or noisy. A noisy experiment delivers only part of the value of full information and uses up only that part of the stock. Today's revenue and the loss of future revenue thus shrink in the same proportion, so lowering quality does not help the seller.

Combining the reduction with the standard screening argument \parencite{Myerson1981,RileyZeckhauser1983} yields the optimal committed mechanism (\Cref{thm:commitment}). It sells full information at a posted price proportional to the remaining information value, so the seller excludes buyers with low types rather than degrading the information. The result holds for any finite number of buyers, and also for infinitely many buyers when the seller discounts future revenue.

This mechanism follows the same principle as selling one indivisible good. Consider a seller who has a single unit of a good and meets the same buyers one at a time, each valuing the good at his type. In each period, she posts the revenue-maximizing price until the good is sold. A buyer buys the information exactly when he would buy the good at her price if it were still unsold. Maximal revenue from information equals maximal revenue from the good times the value of full information at the prior.

Unlike a physical good, however, the same information can be sold repeatedly. When information confirms the action a buyer would have taken anyway, later buyers cannot tell whether he bought, and the seller can sell the same information to them at declining prices. If later buyers could also see who bought, the first purchase would show them an optimal action, and the seller would make at most one sale at a positive price, as with a good. Maximal revenue is nevertheless unchanged (\Cref{prop:disclosure}). When purchases are visible, a purchase uses up more of the remaining information value than when they are hidden, and a rejection uses up less. The two effects offset in expectation.

Information also differs from a good because its seller knows the state. Without commitment to future offers, she chooses each offer after observing the state, so buyers may learn from the offer itself. Nevertheless, every perfect Bayesian equilibrium (PBE) attains the committed optimum (\Cref{thm:no-commitment}). No equilibrium does better, because a committed seller could replicate it. No equilibrium does worse, because the seller can always deviate to a menu of full-information items with fees that depend on the revealed state. The menu has one item for each action, and each item charges in proportion to the loss that its action would cause in the revealed state. Whatever the buyer infers from this menu, the lowest expected fee and his willingness to pay are both proportional to the value of information under his belief, so whether he buys depends only on his type.

The seller's knowledge changes how she charges, not how much she earns. The optimal committed price need not be an equilibrium offer, because in some states the seller would gain by switching to another offer (\Cref{ex:fixed-price}). In the equilibrium we construct (\Cref{prop:existence}), the seller instead offers full information for a single fee that depends on the revealed state. The buyer pays nothing when his uninformed action is already optimal in that state, and he pays more when the information lets him avoid a larger loss. The seller makes this offer in every state, so the offer reveals nothing, and its expected fee equals the committed price. More generally, in every PBE, the seller's revenue in each state is proportional to the loss that an optimal uninformed action incurs in that state.

\paragraph{Related literature.}
We contribute to the literature on selling information, surveyed by \textcite{BergemannBonatti2019}. A seller may distort information to screen buyers with different prior information \parencite{BergemannBonattiSmolin2018}, and \textcite{BabaioffKleinbergPaesLeme2012} study general interactive sales protocols. Private payoff scales also feature in \textcite{BonattiDahlehHorelNouripour2024}, whose buyers compete in a simultaneous downstream game. Our buyers have no direct payoff externalities and rank actions alike. Full information is optimal in one period, and the question is whether observational learning creates a dynamic reason to reduce its quality.

Leakage can favor lower precision in other environments. In \textcite{AdmatiPfleiderer1986}, asset-price leakage can make selling personalized noisy signals preferable to restricting coverage. \textcite{BimpikisCrapisTahbazSalehi2019} show that leakage through signals of competitors' aggregate actions can strengthen incentives to distort precision. \textcite{DoHanLi2025} study direct sharing through a network and find that denser networks weakly reduce the optimal precision of costly data when prior information is sufficiently noisy. \textcite{AliChenZionLillethun2024} study resale by buyers. In our model, by contrast, the information value sold today equals the expected loss of future information value, so controlling access suffices.

\textcite{HornerSkrzypacz2016} and \textcite{FoersterNaermann2025} study sequential information sales to one buyer. In \textcite{MekonnenMurraAntonPakzadHurson2025}, a seller with limited commitment extracts a searching agent's surplus in stationary equilibrium. Closest is \textcite{Lee2026}, who studies sequential information sales with observable actions and seller-chosen ordering. When the buyers face the same decision problem and differ only in their stakes, optimality of selling full information to the buyer with higher stakes follows from his two-buyer revenue formula (Proposition~8). He proves this directly for the binary benchmark with a common belief cutoff (Proposition~2). In his model, the seller knows buyers’ preferences, and buyers observe previously offered experiments. Private types make our allocation problem one of screening, so the seller must price access rather than select the buyer with the highest known value. \Cref{lem:accounting} yields optimal posted prices for arbitrary horizons and private-history-dependent mechanisms. We further allow privately chosen offers to signal the seller's information and characterize every PBE's revenue without commitment to future offers.

Our model of learning from actions builds on \textcite{Banerjee1992,BikhchandaniHirshleiferWelch1992}. \textcite{Ali2018} studies costly information acquisition with observational learning, while \textcite{BoseOroselOttavianiVesterlund2006} study how a monopolist's prices affect learning about product quality. We endogenize the sale of information itself.

Without commitment, the seller is an informed principal \parencite{Myerson1983,MaskinTirole1992}. Unlike the uninformed designer in \textcite{DovalSkreta2022}, she can signal through offers. \textcite{KoesslerSkreta2023} characterize interim-optimal information design and give conditions for supporting an ex ante optimum in PBE. \textcite{Zapechelnyuk2023} establishes related commitment-equivalence results under restrictions on tests and preferences. \textcite{LiuMaVeldkamp2025} show that an inability to restrict future data sales can erode monopoly rents when buyers compete downstream. With our short-lived buyers and no direct payoff externalities, every PBE instead attains the committed optimum under the assumption that the promised experiment and fee are enforced within each transaction.

\Cref{sec:model} presents the model, and \Cref{sec:illustration}
illustrates the main ideas in an example with two states and two actions. \Cref{sec:commitment}
characterizes optimal mechanisms under commitment, and
\Cref{sec:no-commitment} studies a seller who cannot commit to future
offers. \Cref{sec:conclusion} concludes by discussing the findings and their scope. The remaining proofs are in the Appendix.

\section{Model}\label{sec:model}
\subsection{Environment}\label{subsec:environment}
A state \(\omega\) is drawn from a finite set \(\Omega\) according to a
full-support prior \(\mu_1\in\Delta(\Omega)\) and remains fixed. The seller
observes \(\omega\). In each period \(t=1,\ldots,T\), where \(T\le\infty\), a
new buyer arrives, may buy information from the seller, chooses an action
\(a\) from a finite set \(A\), and leaves. A buyer of type \(\theta\ge0\) who
takes action \(a\) and pays \(P\in\mathbb R\) obtains
\(\theta u(a,\omega)-P\). All buyers share the decision problem described by the payoff function
\(u\colon A\times\Omega\to\mathbb R\), which is common knowledge and otherwise
arbitrary. The type measures how much this decision matters to a buyer.
For any belief \(\mu\) and any \(\theta>0\), the actions that maximize
\(\theta\E_\mu[u(a,\omega)]\) are those that maximize
\(\E_\mu[u(a,\omega)]\). Buyers of positive type who hold the same belief
therefore have the same optimal actions. A buyer of higher type, however,
gains more from a better decision and so values information more. Payments
are unrestricted in sign, and a negative \(P\) is a subsidy to the buyer.
Types are private information. They are drawn independently across buyers
and independently of the state, from the same continuous distribution
function \(F\) on \(\mathbb R_+\) in every period. The support of \(F\) has
infimum \(0\) and supremum \(\thetabar\in(0,\infty)\), and we write
\(\Theta=[0,\thetabar]\).
Everyone is risk neutral, providing information is costless, and the seller's discount factor is \(\delta\in[0,1]\), with \(\delta<1\) if
\(T=\infty\).
Buyers have no information about the state other than what they learn in
their own transactions and from past actions.

In the seismic example of the introduction, \(\omega\) indicates whether
the area holds oil, \(a\) is whether the buyer drills, and \(\theta\) is the
size of his investment. The seller knows \(\omega\), and the data she sells
are a signal about \(\omega\). Seismic data libraries also motivate costless
repeated sales. Geophysical companies survey in anticipation of demand and
keep licensing completed data \parencites[178]{HendricksPorter2014}[28]{TGS2025},
so the survey cost is sunk when those data are licensed.

Each buyer observes the \emph{public history} \(h_t=(a_1,\ldots,a_{t-1})\)
of past actions. Offers, purchases, signals, and payments are observed only
by the seller and the buyer concerned, so each buyer observes the actions of
earlier buyers but not their transactions. Payments are made before the buyer
chooses his action and cannot depend on it, so actions are observable but not
contractible. In \Cref{subsec:disclosure}, we extend the model so that later
buyers also observe transactions. In \Cref{sec:no-commitment}, we analyze the
case in which transactions are private and the seller cannot commit to future
offers.

\subsection{Values of information}\label{subsec:values}
For a belief \(\mu\in\Delta(\Omega)\), let
\begin{equation}\label{eq:values}
 U(\mu)=\max_{a\in A}\E_\mu[u(a,\omega)],\qquad
 V(\mu)=\E_\mu[\ubar(\omega)]-U(\mu),
\end{equation}
where \(\ubar(\omega)=\max_{a\in A}u(a,\omega)\). A buyer of type one
obtains \(U(\mu)\) if he acts on belief \(\mu\) alone and
\(\E_\mu[\ubar(\omega)]\) if he learns the state. Their difference \(V(\mu)\) is the \emph{value of full
information}. It is nonnegative and concave, and \(V(\mu)=0\) if and only if
some action is optimal in every state in the support of \(\mu\).

\subsection{Mechanisms under commitment}\label{subsec:mechanisms}
In the commitment benchmark, the seller commits to a mechanism at the outset,
before she learns the state. Fix a finite
signal set \(S\) with at least \(\max\{|A|,|\Omega|\}\) elements, enough for a
signal to reveal the state or to recommend an action. An
\emph{item} \(x=(\pi,\tau)\) consists of an \emph{experiment}
\(\pi:\Omega\to\Delta(S)\) and a \emph{fee schedule} \(\tau:S\to\mathbb R\).
A buyer who buys it observes a signal \(s\) drawn from \(\pi(\cdot\mid\omega)\)
and pays \(\tau(s)\). He then chooses his action without observing the state.
In each period, a mechanism asks the buyer to report his type and sells him
an item that depends on his report and on what happened earlier. Formally, a
\emph{mechanism} specifies, for each period \(t\), an experiment and a fee
schedule
\begin{equation}\label{eq:direct}
 \pi_t(\cdot\mid\omega,h_t,\hat\theta^t,s^t,\hat\theta_t)\in\Delta(S),\qquad
 \tau_t(\cdot\mid h_t,\hat\theta_t)\colon S\to\mathbb R,
\end{equation}
where \(h_t\) is the public history of earlier actions, \(\hat\theta_t\in\Theta\)
is the current report, and \(\hat\theta^t=(\hat\theta_1,\ldots,\hat\theta_{t-1})\) and
\(s^t=(s_1,\ldots,s_{t-1})\) collect the earlier reports and signals. The
buyer pays \(P_t=\tau_t(s_t\mid h_t,\hat\theta_t)\). Earlier reports and signals
form the seller's private record. The experiment may depend on this record,
whereas the fee schedule depends only on what the buyer knows, so his payment
reveals nothing beyond his signal. By the revelation principle
\parencite{Myerson1982,Myerson1986}, restricting attention to mechanisms of
this form is without loss of generality (\Cref{app:static}). We also require
payments to be integrable, so that revenue and the expected payment after any
report are well defined.

After observing his signal \(s_t\), the buyer chooses an action that
maximizes his expected payoff given his information. All positive types have
the same set of optimal actions. The revenue bounds hold for any optimal
tie-breaking rule. Probabilities are those induced by the mechanism when earlier
buyers report truthfully and act optimally, and beliefs at every public
history of positive probability follow from Bayes' rule. The \emph{public
belief} \(\mu_t\) is given by \(\mu_t(\omega)=\Pr(\omega\mid h_t)\) for each
\(\omega\in\Omega\), and \(V(\mu_t)\) is the \emph{remaining information
value}.

At a public history \(h_t\) of positive probability, let \(\E_t^{\theta'}\)
denote expectation under the law obtained by drawing the state and the earlier
private record conditional on \(h_t\), then running the mechanism with the current
report fixed at \(\theta'\). This law is defined for every report, even if no
buyer makes it with positive probability. If a buyer does not buy any information, he acts on
the public belief \(\mu_t\) and obtains \(\theta U(\mu_t)\). Relative to
this outside option, a buyer of type
\(\theta\) who reports \(\theta'\) gains \(\theta q_t(\theta')-p_t(\theta')\),
where
\begin{equation}\label{eq:gain}
 q_t(\theta')=\E_t^{\theta'}\Bigl[\max_{a\in A}\E_t^{\theta'}\bigl[u(a,\omega)\mid s_t\bigr]\Bigr]-U(\mu_t)
\end{equation}
is the \emph{information value} of the item obtained by reporting
\(\theta'\), and \(p_t(\theta')=\E_t^{\theta'}[P_t]\) is its expected payment.
The first term in \eqref{eq:gain} is the expected payoff, before scaling by
type, of a buyer who observes the signal of this item and then acts
optimally, and \(U(\mu_t)\) is the
payoff from acting on the public belief alone. Their difference measures how
much the item improves the buyer's decision. We consider mechanisms that
satisfy, for each \(t\) and at every public history of positive probability,
\begin{align}
 \theta q_t(\theta)-p_t(\theta)&\ge\theta q_t(\theta')-p_t(\theta')
   &&\text{for all }\theta,\theta'\in\Theta,\tag{IC}\label{eq:IC}\\
 \theta q_t(\theta)-p_t(\theta)&\ge0
   &&\text{for all }\theta\in\Theta.\tag{IR}\label{eq:IR}
\end{align}
The incentive-compatibility constraint \IC{} requires that no type gains by
misreporting, and the individual-rationality (participation) constraint
\IR{} requires that, for every type, participating truthfully is at least
as good as the outside option. These
requirements apply only at public histories of positive probability. The PBE
of \Cref{def:PBE} instead requires sequential rationality at every
information set. The seller designs a mechanism that satisfies \IC{} and
\IR{} to maximize her revenue \(\E[\sum_{t=1}^T\delta^{t-1}P_t]\), and we call
the supremum of this revenue the \emph{maximal revenue}.

\section{An illustration}\label{sec:illustration}
Let \(\omega\in\{0,1\}\), where \(\omega=1\) means that a prospect is good,
and let \(a\in\{0,1\}\), where \(a=1\) means that a firm invests. The payoff
function is \(u(1,\omega)=2\omega-1\) and \(u(0,\omega)=0\), so investing
yields \(1\) if the prospect is good and \(-1\) if it is bad, and staying
out yields zero. For a belief \(\mu\), write \(m=\mu(1)\) for the probability of the good
state, and let \(m_t=\mu_t(1)\) be the public belief in period \(t\).
Then \(U(m)=\max\{2m-1,0\}\) and \(V(m)=m-U(m)=\min\{m,1-m\}\). The
prior is \(m_1=3/5\), so an uninformed firm invests, and types are uniform
on \([0,1]\). An indifferent firm invests.

\begin{figure}[t]
\centering
\begin{tikzpicture}
\begin{axis}[
  name=left, width=0.48\textwidth, height=0.45\textwidth,
  xmin=0, xmax=1, ymin=0, ymax=0.56,
  xtick={0,0.2,0.4,0.6,0.8,1}, ytick={0,0.1,0.2,0.3,0.4,0.5},
  tick label style={font=\normalsize}, label style={font=\normalsize},
  xlabel={Public belief $m$}, ylabel={$V(m)$},
  title={(a) Learning from actions}, title style={font=\normalsize},
  clip=false]
  \addplot[thick, domain=0:1, samples=3] {min(x,1-x)};
  \addplot[dashed] coordinates {(0,0) (0.6667,0.3333)};
  \addplot[only marks, mark=*, mark size=1.8pt] coordinates {(0.6,0.4)};
  \addplot[only marks, mark=square*, mark size=1.8pt] coordinates {(0,0) (0.6667,0.3333)};
  \addplot[only marks, mark=diamond*, mark size=2.4pt, fill=white] coordinates {(0.6,0.3)};
  \draw[->, thin] (axis cs:0.6,0.385) -- (axis cs:0.6,0.318);
  \node[font=\normalsize, anchor=east] at (axis cs:0.59,0.352) {$Q_1$};
  \node[font=\normalsize, anchor=south west] at (axis cs:0.62,0.405) {prior};
  \node[font=\normalsize, anchor=north] at (axis cs:0.6,0.27) {mean};
  \node[font=\normalsize, anchor=west] at (axis cs:0.69,0.335) {$a_1=1$};
  \node[font=\normalsize, anchor=south west] at (axis cs:0.1,0.004) {$a_1=0$};
\end{axis}
\begin{axis}[
  at={(left.east)}, anchor=west, xshift=1.65cm,
  width=0.48\textwidth, height=0.45\textwidth,
  xmin=0.5, xmax=10.5, ymin=-0.01, ymax=0.33,
  xtick={1,4,7,10}, ytick={0,0.1,0.2,0.3},
  tick label style={font=\normalsize}, label style={font=\normalsize},
  xlabel={Period $t$}, ylabel={Price $\tfrac34V(m_t)$},
  title={(b) Repeated hidden sales}, title style={font=\normalsize},
  legend style={font=\normalsize, draw=none, fill=none, at={(0.5,-0.32)}, anchor=north, cells={anchor=west}}]
  \addplot[thick, mark=o, mark size=1.6pt, domain=1:10, samples=10]
    {0.75*(0.4*0.75^(x-1))/(0.6+0.4*0.75^(x-1))};
  \addlegendentry{every firm invests}
  \addplot[thick, dashed, mark=x, mark size=2pt] coordinates {
    (1,0.3) (2,0.25) (3,0.204545) (4,0.164634) (5,0) (6,0) (7,0) (8,0) (9,0) (10,0)};
  \addlegendentry{bad state, first purchase at $t=4$}
\end{axis}
\end{tikzpicture}
\caption{The binary investment example with \(T=\infty\), \(m_1=3/5\),
uniform types, and \(\delta=8/9\), so that the optimal cutoff is \(z=3/4\).
(a)~Learning from actions in the first period. A firm stays out with probability
\((2/5)(1/4)=1/10\), which reveals the bad state, and invests with
probability \(9/10\), which raises the public belief to \(2/3\). The
expected remaining information value falls from \(2/5\) to \(3/10\), by the
average information value \(Q_1=1/10\). (b)~Prices under the optimal committed policy. Along the path on which every firm invests, purchases leave no trace
and the information is sold repeatedly at declining prices; in the bad
state, the first purchase reveals the state and prices drop to zero.}
\label{fig:learning}
\end{figure}
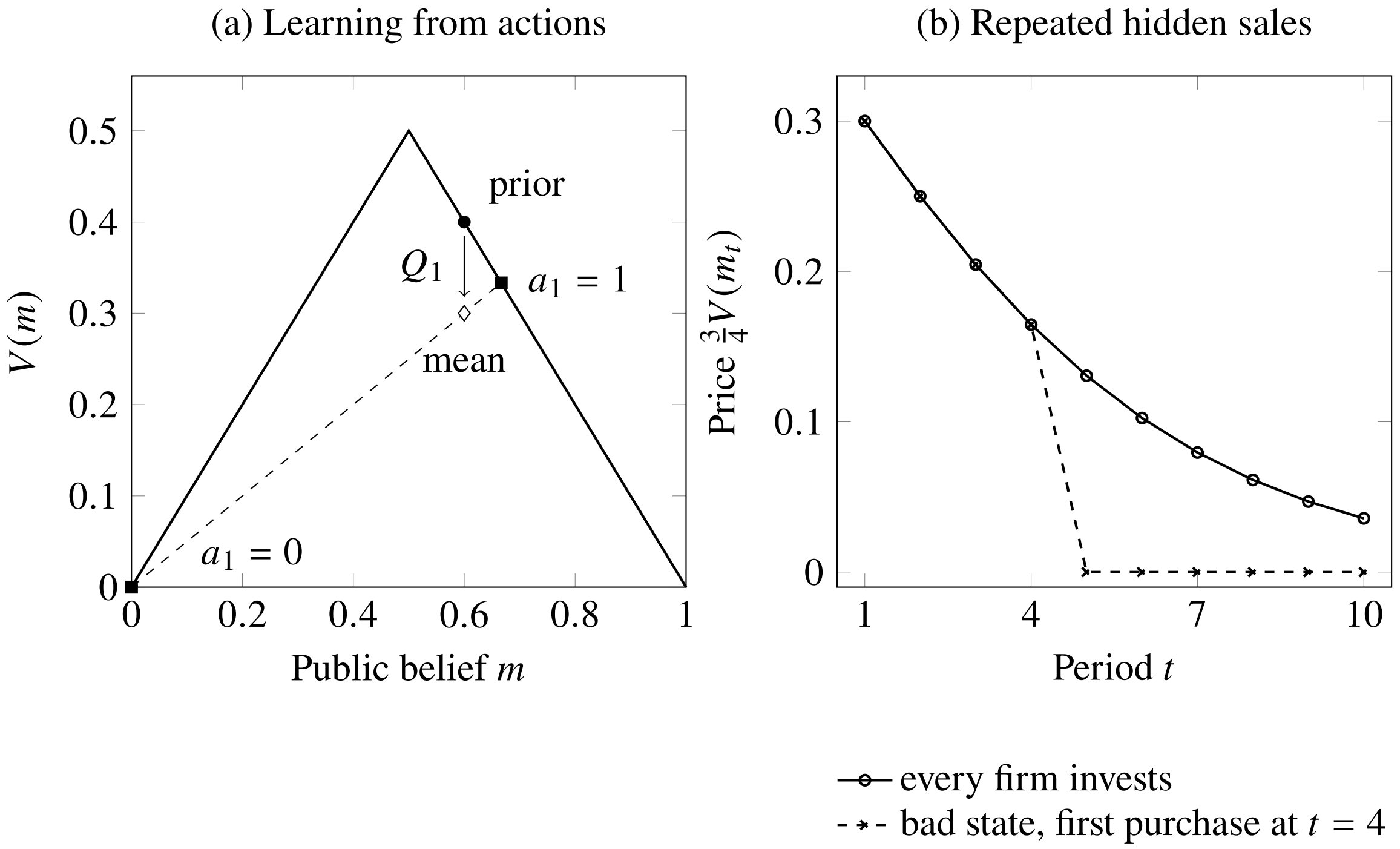

Buyers learn from one another's actions, and what they learn reduces the
information that the seller can sell to later buyers. Suppose that, at a
public belief \(m\ge1/2\), the seller sells full
information at a price that firms with types above \(z\) accept. A firm that buys and learns that the prospect is
bad stays out; every other firm invests. Staying out therefore reveals the
bad state, and investing raises the public belief from \(m\) to
\(m'=m/[m+(1-m)F(z)]\ge m\). A firm that buys avoids a loss of one in the bad state, so the information
value it obtains is \(1-m=V(m)\), and the
average information value is \(Q=(1-F(z))V(m)\). Investing occurs with probability
\(m+(1-m)F(z)\), so the expected remaining information value is
\[
 [m+(1-m)F(z)]\,V(m')=(1-m)F(z)=V(m)-Q.
\]
The expected remaining information value falls by exactly the average information value sold.
\Cref{fig:learning}(a) depicts the first period for \(z=3/4\).

Noisy information would preserve more information value for later buyers,
but it does not help the seller. Suppose that she sells an experiment that detects a bad
prospect only with probability \(\beta\in(0,1]\): it sends a warning with
probability \(\beta\) in the bad state and never in the good state. A firm
without a warning invests. The experiment's information value is
\(\beta V(m)\), and firms with types above \(z\) buy it at price
\(z\beta V(m)\). The same calculation gives the expected remaining information value
\(V(m)-\beta (1-F(z))V(m)\): the experiment reveals less to later firms, but
in exact proportion to the information value that it delivers. If each unit of
remaining information value is worth \(c\) to the seller in continuation
revenue, her revenue from the current and future buyers is
\[
 z\beta V(m)(1-F(z))+c[V(m)-\beta (1-F(z))V(m)]=cV(m)+\beta V(m)(z-c)(1-F(z)).
\]
This is linear in \(\beta\). Whenever a sale is worthwhile, that is, when
\(z>c\), the seller sets \(\beta=1\) and chooses \(z\) to maximize \((z-c)(1-F(z))\), which is the monopoly problem for a
good with marginal cost \(c\). \Cref{sec:commitment} shows that the same
linearity holds for every experiment and every mechanism.

Continuation revenue is indeed proportional to the remaining information
value, with a coefficient that depends only on the number of remaining buyers
(\Cref{thm:commitment}). With infinitely many buyers, the coefficient \(r_\infty\) solves
\(r_\infty=\max_z\{z(1-F(z))+\delta r_\infty F(z)\}\), the equation for the value of selling a
single good, and \(c=\delta r_\infty\). For \(\delta=8/9\), the solution is
\(r_\infty=9/16\) with cutoff \(z=3/4\). The seller charges \((3/4)V(m_t)\) in
every period, which is \(3/10\) in the first period, and her expected
revenue is \(r_\infty V(m_1)=9/40\). Because the price is proportional to
\(V(m_t)\), it moves with the public belief. In the good state, every firm
invests whether or not it buys, so purchases leave no trace. The seller keeps selling at prices that decline as
investments accumulate and the public belief rises
(\Cref{fig:learning}(b)). In the bad state, the first purchase reveals the
state, and later prices are zero.

The same revenue is attainable without commitment. If the seller chooses
each offer after observing the state, the equilibrium
of \Cref{sec:no-commitment} replaces the fixed price \(3/10\) by a fee of
\(3/4\) when the information reveals a bad prospect and no fee otherwise. A
firm pays only when the information changes its decision, and the expected
fee under the public belief is \((2/5)(3/4)=3/10\).

\section{Optimal mechanisms under commitment}\label{sec:commitment}
\subsection{Learning from actions}\label{subsec:accounting}
Fix a mechanism that satisfies \IC{} and \IR{} and a public history \(h_t\) of positive
probability. With the information value \(q_t\) and the expected payment \(p_t\)
of \eqref{eq:gain}, define the \emph{average information value} by
\(Q_t=\int_\Theta q_t(\theta)\,\dd F(\theta)\).
Note that \(Q_t\) averages information values over types without weighting
them by \(\theta\). We call the period-\(t\) part of a mechanism
at \(h_t\) the \emph{current mechanism}; it satisfies \IC{} and \IR{} if these
constraints hold at \(h_t\).

\begin{lemma}\label{lem:accounting}
For every mechanism that satisfies \IC{} and \IR{}, at every public history \(h_t\) of
positive probability,
\begin{equation}\label{eq:accounting}
 \E[V(\mu_{t+1})\mid h_t]=V(\mu_t)-Q_t.
\end{equation}
\end{lemma}

\begin{proof}
Fix a public history \(h_t\) of positive probability. A buyer of
positive type takes an action \(a_t\) that is optimal at his posterior given his report and \(s_t\). Taking conditional expectations given \(a_t\)
preserves these optimality inequalities. Thus \(a_t\) is optimal at the next
public belief \(\mu_{t+1}\), and
\(\E[U(\mu_{t+1})\mid h_t]=\E[u(a_t,\omega)\mid h_t]=U(\mu_t)+Q_t\), because
\(a_t\) attains the maximum in \eqref{eq:gain} and type zero has
probability zero.
Because beliefs are martingales,
\(\E\bigl[\E_{\mu_{t+1}}[\ubar(\omega)]\bigm| h_t\bigr]=\E_{\mu_t}[\ubar(\omega)]\).
Subtracting gives \eqref{eq:accounting}.
\end{proof}
\Cref{lem:accounting} holds in expectation, so the realized remaining information value may rise or fall.

\subsection{The one-period problem}\label{subsec:one-period}
Suppose that each unit of remaining information value at the next public
history is worth \(c\ge0\) in continuation revenue. By
\Cref{lem:accounting}, the revenue from the current buyer plus continuation
revenue equals
\begin{equation}\label{eq:one-period}
 \int_\Theta p_t\,\dd F+c\,\E[V(\mu_{t+1})\mid h_t]
 =cV(\mu_t)+\int_\Theta[p_t(\theta)-c\,q_t(\theta)]\,\dd F(\theta).
\end{equation}
Thus \(c\) is the marginal cost of information value: each unit delivered to
the current buyer destroys \(c\) units of continuation revenue, whichever
experiment provides it. The next lemma is the envelope characterization of \IC{} and \IR{} due to
\textcite{Myerson1981}.

\begin{lemma}\label{lem:envelope}
In every mechanism that satisfies \IC{} and \IR{}, at every public history \(h_t\) of
positive probability, \(q_t\) is nondecreasing with values in
\([0,V(\mu_t)]\), \(p_t(0)\le0\), and
\begin{equation}\label{eq:envelope}
 p_t(\theta)=p_t(0)+\theta q_t(\theta)-\int_0^\theta q_t(x)\,\dd x,
  \qquad\theta\in\Theta.
\end{equation}
\end{lemma}

Define the one-period value
\begin{equation}\label{eq:Gamma}
 \Gamma(c)=\max_{z\in\Theta}\{z(1-F(z))+cF(z)\},
\end{equation}
and call each maximizer an \emph{optimal cutoff} for \(c\).
Since \(z(1-F(z))+cF(z)=c+(z-c)(1-F(z))\), the difference \(\Gamma(c)-c\) is the
maximal profit of a
monopolist who sells one good at marginal cost \(c\) to a buyer whose value is
distributed according to \(F\).

\begin{proposition}\label{prop:one-period}
For every \(c\in[0,\thetabar]\), the supremum of \eqref{eq:one-period} over
current mechanisms that satisfy \IC{} and \IR{} equals \(V(\mu_t)\Gamma(c)\). For every
optimal cutoff \(z\) for \(c\), selling full information at the posted price
\(zV(\mu_t)\) attains it.
\end{proposition}

As a mechanism, selling full information at the posted price \(zV(\mu_t)\)
works as follows. A buyer who reports a type of at least \(z\) learns the
state and pays \(zV(\mu_t)\), and a buyer who reports a lower type receives
no information and pays nothing. A buyer of type \(\theta\) gains
\((\theta-z)V(\mu_t)\) from buying, so this mechanism satisfies \IC{} and
\IR{}, and a buyer buys if and only if his type is at least \(z\).

A nondecreasing \(q_t\) is a mixture of cutoff rules: each cutoff gives the
full information value \(V(\mu_t)\) to types at or above it and nothing to
types below it. The envelope
formula makes revenue net of the opportunity cost linear in this mixture,
so a single optimal cutoff suffices. Partial information reduces revenue and
opportunity cost in the same proportion. This is the posted-price logic for
a buyer whose value is linear in quantity \parencite{RileyZeckhauser1983}.

Optimal cutoffs exist and lie strictly between \(c\) and \(\thetabar\) when \(c<\thetabar\). The map \(\Gamma\) is nondecreasing, \(1\)-Lipschitz, and maps \([0,\thetabar]\) into itself. These elementary properties are proved with \Cref{prop:one-period} in Appendix~\ref{app:static}.

\subsection{Optimal dynamic mechanisms}\label{subsec:dynamic}
Let \(r_0=0\) and, for \(n\ge1\),
\begin{equation}\label{eq:recursion}
 r_n=\Gamma(\delta r_{n-1})=\max_{z\in\Theta}\{z(1-F(z))+\delta r_{n-1}F(z)\},
\end{equation}
Fix any selection \(z(c)\) of an optimal cutoff for each \(c\), and set
\(z_n=z(\delta r_{n-1})\).
For \(\delta<1\), which we assume whenever \(n=\infty\), the map
\(r\mapsto\Gamma(\delta r)\) is a contraction on
\([0,\thetabar]\) by these properties; let \(r_\infty\) be its unique
fixed point and set \(z_\infty=z(\delta r_\infty)\). With the convention \(\infty-1=\infty\),
\eqref{eq:recursion} and the definition of \(z_n\) then also hold for
\(n=\infty\).
In period \(t\), \(n_t=T-t+1\) buyers remain, with \(n_t=\infty\) if
\(T=\infty\). Combining \Cref{lem:accounting} with \Cref{prop:one-period} for
the marginal cost \(c=\delta r_{n_t-1}\), which lies in \([0,\thetabar]\)
by the properties of \(\Gamma\), gives, for every mechanism that satisfies
\IC{} and \IR{} and every public history \(h_t\) of positive probability,
\begin{equation}\label{eq:reduction}
 \E[P_t+\delta r_{n_t-1}V(\mu_{t+1})\mid h_t]\le r_{n_t}V(\mu_t),
\end{equation}
with equality if the seller posts the price \(z_{n_t}V(\mu_t)\) for full
information in period \(t\). The dynamic problem thus reduces to a sequence
of one-period problems. The left side of \eqref{eq:reduction} is the revenue from the current buyer
plus the remaining information value, priced at \(\delta r_{n_t-1}\) per unit.
The bound uses only the actual conditional law of the state and the
seller's private record at \(h_t\), so it holds whatever the mechanism does
with that record. Together with the argument for general mechanisms in
\Cref{app:static}, it shows that conditioning
on the seller's private record, using state-contingent payments, or allowing
multiround communication cannot raise revenue above the value of a
one-period problem in which each unit of information value costs
\(\delta r_{n_t-1}\).

\begin{theorem}\label{thm:commitment}
\begin{enumerate}[label=(\alph*)]
\item The maximal revenue is \(r_TV(\mu_1)\).
\item Posting the price \(z_{n_t}V(\mu_t)\) for full information in each
period \(t\) attains it.
\end{enumerate}
\end{theorem}

Discounting and summing the inequalities \eqref{eq:reduction} over periods
cancels the intermediate information-value terms, and the optimal
posted-price policy attains equality in every period. In the
infinite horizon, the discounted terminal information value vanishes
because \(V\) is bounded. The proof also gives
\begin{equation}\label{eq:ratio}
 r_\infty=\lim_{n\to\infty}r_n=\max_{z\in\Theta}\frac{z(1-F(z))}{1-\delta F(z)}.
\end{equation}

The coefficient \(r_n\) is the maximal revenue from selling a single good.
Suppose that a seller who can commit sells one indivisible good, which she
does not value, to \(n\) buyers who arrive one per period and whose values
for the good are drawn independently from \(F\). If she posts the price
\(z\) to the first buyer, she earns \(z(1-F(z))\) now and, with probability
\(F(z)\), the value of the same problem with \(n-1\) buyers, discounted by
\(\delta\); by
\eqref{eq:recursion}, the best posted prices yield \(r_n\).
\textcite{RileyZeckhauser1983} show that a seller who can commit should
quote a take-it-or-leave-it price to each buyer, so \(r_n\) is the maximal
revenue from the good; \Cref{app:dynamic} gives a direct proof. Information
thus sells like a single good whose value is scaled by \(V(\mu_1)\), even
though buyers learn from one another. When \(T=\infty\), under the policy
of part (b), \Cref{lem:accounting} gives
\(\E[V(\mu_t)]=F(z_\infty)^{t-1}V(\mu_1)\): the expected remaining
information value declines at the same rate as the probability that a
single good remains unsold under the posted price \(z_\infty\).

\subsection{Disclosing transactions}\label{subsec:disclosure}
The commitment result does not require transactions to remain private. Suppose that, after buyer \(t\) acts, a record \(D_t\) is made public, so that
\(h_{t+1}=(h_t,a_t,D_t)\). Extending the notation of \Cref{subsec:mechanisms}, let \(s_t\) collect everything that buyer observes before acting, including his payment and his private randomization. A disclosure rule adds no information about the state beyond the buyer's information if
\begin{equation}\label{eq:disclosure}
 D_t\mathrel{\perp\!\!\!\perp}\omega
 \mid(h_t,\theta_t,s_t,a_t).
\end{equation}
This includes disclosing whether he bought, what he paid, or any part of the transaction that he observed. The record may be informative to later buyers; the condition only requires that it not reveal something about the state that was unknown to the buyer when he acted. Fix a disclosure rule satisfying \eqref{eq:disclosure} in every period under every committed mechanism and optimal buyer strategies. All other assumptions are unchanged. In this extension, the maximal revenue is the supremum of revenue over the general committed mechanisms of \Cref{app:static} with optimal buyer strategies under the fixed disclosure rule.

\begin{proposition}\label{prop:disclosure}
Suppose that the disclosure rule satisfies \eqref{eq:disclosure}, and let the
public belief \(\mu_t\) condition on both past actions and past records.
\begin{enumerate}[label=(\alph*)]
\item The maximal revenue is \(r_TV(\mu_1)\).
\item Posting the price \(z_{n_t}V(\mu_t)\) for full information in each
period \(t\) attains it.
\item If the record reveals whether the buyer bought, at most one buyer pays
a positive price under this policy.
\end{enumerate}
\end{proposition}

To see why revenue is unchanged, consider the case in which the record
reveals whether the buyer bought full information under the optimal posted
price. A buyer who buys learns the state and takes an action that is optimal
in it. A later buyer who sees a purchase and the resulting action knows that
this action is optimal in every state consistent with what he observes, so
he can imitate it and needs no information: remaining information value
drops to zero. A rejection reveals only that the type was below the cutoff,
which is independent of the state, so the public belief does not move.
Disclosure thus makes learning all or nothing. With hidden purchases, later
buyers see only actions, which mix informed and uninformed choices, and the
public belief moves gradually.

The expected remaining information value is nevertheless the same. Consider
the first period of the example in \Cref{sec:illustration}, with
\(m_1=3/5\) and \(z=3/4\). When purchases are hidden, a firm seen investing
raises the public belief to \(2/3\), leaving remaining information value
\(1/3\). When purchases are public, this belief splits. One in six investing
firms bought; the purchase reveals the good state, and remaining information
value falls by \(1/3\) to zero. The other five in six rejected; the
rejection reveals nothing about the state, so the belief stays at \(3/5\),
and remaining information value rises by \(1/15\) to \(2/5\). The loss after
a purchase exactly offsets the gain after a rejection, since
\((1/6)(1/3)=(5/6)(1/15)\). A firm that stays out reveals the bad state in
either case. Because maximal continuation revenue is proportional to
remaining information value, only its expectation matters, and revenue is
unchanged. Only the timing of sales changes. With public
purchases, the first sale exhausts the market, which is part (c) of
\Cref{prop:disclosure}, whereas hidden purchases allow the same information
to be sold repeatedly at declining prices.

The offset is exact because disclosure splits the public belief only among
beliefs at which the observed action remains optimal. On that set, the value
of acting on the public belief, \(U(\mu)=\E_\mu[u(a,\omega)]\) for the
observed action \(a\), is linear in \(\mu\), and so is
\(\E_\mu[\ubar(\omega)]\). Remaining information value is therefore linear
there as well (in the example, \(V(m)=1-m\) whenever investing is optimal),
and splitting beliefs by Bayes' rule leaves its expectation unchanged.
Condition \eqref{eq:disclosure} guarantees that the split stays in this set:
given the buyer's information, the record is independent of the state, so it
cannot reveal anything that would make his action suboptimal. A record that
revealed state information the buyer lacked could change the optimal action.
By the convexity of \(U\), remaining information value could then fall by
more than the information value sold, and each sale would cost the seller
more future revenue.

\section{Selling without commitment to future offers}\label{sec:no-commitment}
\subsection{The offer game}\label{subsec:offer-game}
The seller now chooses each offer after observing the state and her private
history, which together form her \emph{type}, and she cannot commit to future
offers. She does commit within a
transaction: the experiment that she offers is run on the true state, and
the stated fees are paid. Only the current buyer observes the offer, and
later buyers continue to observe only actions.
The current buyer knows that the seller chose the offer knowing the state.
He may therefore learn from the offer itself, before buying any information.
His inference affects both the value of the experiment and the payment he
expects to make.

Offers consist of items \(x=(\pi,\tau)\) as in \Cref{subsec:mechanisms}.
Because the buyer sees the offer, he again knows the fee schedule of the
item he selects. An \emph{offer} is a menu \(M\): a nonempty compact set
of items, viewed as a subset of \(\Delta(S)^\Omega\times\mathbb R^S\). A menu that contains only an uninformative item with zero fees amounts to
making no offer. After observing his type and the menu, the
buyer rejects or selects an item \(x\); he then observes a signal
\(s\sim\pi(\cdot\mid\omega)\), pays \(\tau(s)\), and chooses an action.
In the offer game, the seller's private history records the past menus, selections,
signals, and payments, together with her randomizations. Seller strategies,
including deviations, must keep the expected discounted sum of the largest
absolute fees in the offered menus finite from every seller information set
on, so that revenues are well defined.

An assessment consists of strategies and beliefs. We suppress the period
index and write \(h\) for a public history. The seller's strategy chooses a
menu, possibly at random, given her type and the public history. A buyer's
strategy maps his type, the public history, and the menu to a lottery over
rejection and the items, and a rejection or the subsequent signal to a
lottery over actions. Because offers may depend on the seller's private
history, buyers form beliefs about her whole type, not only about the state.
At each public history \(h\), the \emph{public belief} is the joint
distribution of the state and the seller's private history that the current
buyer holds before seeing the menu. As in \Cref{subsec:mechanisms}, we
also call its state marginal \(\mu_h\) the public belief.
After seeing the menu, the buyer holds a belief about the seller's type,
which he updates after the signal. The seller believes that the current
buyer's type is distributed according to \(F\). From any information set on, the seller's payoff is her discounted
revenue, and a buyer's payoff is \(\theta u(a,\omega)-P\).

\begin{definition}\label{def:PBE}
An assessment is a \emph{perfect Bayesian equilibrium (PBE)} if the
following conditions hold.
\begin{enumerate}[label=(\roman*)]
\item \emph{Sequential rationality.} At every information set, each
player's continuation strategy is optimal,
given her or his belief and the other players' strategies.
\item \emph{Bayes' rule wherever possible.} At every public history \(h\),
including histories of zero probability, (a) the buyer's belief about the
seller's type after a menu agrees, for almost every menu under the distribution
induced by the public belief and the seller's strategy, with the conditional
law given the menu; (b) after any menu and any selected item, the buyer updates
by Bayes' rule at every signal with positive likelihood under his belief;
and (c) the next public belief follows from the current public belief and
the strategies after every action of positive probability.
\end{enumerate}
\end{definition}

A belief is a distribution over the histories in an information set.
Chance moves of zero probability are omitted from the game tree, so these
are the histories that are consistent with the player's observations and
feasible under some strategies. In particular, after a signal, the buyer's
posterior excludes every state in which the selected experiment cannot
generate that signal. After an unexpected menu, by contrast, the buyer may
reconsider states that the public belief excludes: every menu can be
offered in every state, the exclusion was inferred from earlier equilibrium
behavior, and the unexpected offer calls that inference into question.

Allowing beliefs to change after unexpected menus is important for equilibrium existence. If a buyer were required to keep excluding a state after every unexpected menu, the seller in that state could offer full revelation, charge an arbitrarily large fee there, and pay a small subsidy in every other state. The buyer would strictly prefer to buy, expecting the subsidy, while the seller would collect the large fee. Such a restriction on beliefs would therefore prevent equilibrium.

\subsection{An equilibrium with state-contingent fees}\label{subsec:candidate}
We start from a decision the buyer would optimally take without purchasing
information. Full information lets him replace this decision with one best
suited to the revealed state. The contract charges in proportion to this
potential improvement, measured in the common payoff \(u\). The revealed
state determines the payment before the buyer acts; the contract does not
condition on the action he subsequently chooses. We allow a lottery over
uninformed optimal actions when there are ties.

For a lottery \(\lambda\in\Delta(A)\), write
\(u(\lambda,\omega)=\sum_a\lambda(a)u(a,\omega)\), and let
\(d_\lambda(\omega)=\ubar(\omega)-u(\lambda,\omega)\ge0\) be its \emph{decision loss} in state \(\omega\).
We identify each action with the degenerate lottery on it. For each state,
fix an action \(a^*_\omega\in\arg\max_a u(a,\omega)\). At each public history
\(h\), the equilibrium selects a \emph{reference lottery}
\(\lambda_h\in\Delta(A)\) that is optimal under the public belief,
\(\sum_\omega\mu_h(\omega)u(\lambda_h,\omega)=U(\mu_h)\), and we write
\begin{equation}\label{eq:loss}
 d_h=d_{\lambda_h},\qquad\text{so that}\qquad \E_{\mu_h}[d_h(\omega)]=V(\mu_h).
\end{equation}
The initial reference may be any lottery optimal under \(\mu_1\). At every later on-path history, \(\lambda_h\) is a single action. Every seller
type offers the single item \(x_h^*\) that reveals the state, sending a
different signal in each state, and charges the fee
\begin{equation}\label{eq:fee}
 z_nd_h(\omega)\qquad\text{when the revealed state is }\omega,
\end{equation}
where \(n\) is the number of buyers remaining at \(h\). Because every seller type offers
this item, seeing it leaves the buyer's public belief unchanged. The fee is zero when the
information confirms the reference decision and positive when it reveals a
loss that the buyer can avoid. The investment contract in
\Cref{sec:illustration} illustrates this rule. The expected fee under the
public belief, \(z_nV(\mu_h)\), equals the committed posted price.
A buyer of type \(\theta\) therefore gains
\((\theta-z_n)V(\mu_h)\) from buying rather than rejecting.
We select the optimal rule of buying if and only if \(\theta\ge z_n\).
(When \(V(\mu_h)=0\),
all buyers are indifferent, and we keep the same rule.) A buyer who buys takes
\(a^*_\omega\); a buyer who rejects draws his action from \(\lambda_h\).

Public beliefs follow Bayes' rule after every action of positive
probability, and the next reference is then that action, which is optimal
under the new belief by the argument behind \Cref{lem:accounting}. After an
action \(a\) of zero probability, the next public belief and reference are
chosen so that
\begin{equation}\label{eq:domination}
 d_{(h,a)}(\omega)\le d_a(\omega)\qquad\text{for every }\omega\in\Omega,
\end{equation}
that is, the new reference does at least as well as \(a\) in every state.
The domination argument in Appendix~\ref{app:no-commitment} shows that such a pair
exists even when \(a\) is never optimal. This choice completes the beliefs after unexpected actions.

\begin{lemma}\label{lem:statewise}
Under this policy, at every public history \(h\) at which \(n\) buyers
remain, the seller's expected continuation revenue in each state
\(\omega\in\Omega\) is \(r_nd_h(\omega)\), whatever her private history.
\end{lemma}

The lemma holds even in states to which \(\mu_h\) assigns zero probability.
A purchase in state \(\omega\) yields \(z_nd_h(\omega)\) and leaves no
decision loss in that state for future buyers, because the buyer's action
\(a^*_\omega\) is optimal in that state. A rejection leads to an action
drawn from \(\lambda_h\), which preserves the expected decision loss
\(d_h(\omega)\). With \(n\) buyers remaining, the statewise revenue is
therefore
\((1-F(z_n))z_nd_h(\omega)+\delta F(z_n)r_{n-1}d_h(\omega)=r_nd_h(\omega)\).
Averaging over \(\mu_h\) gives the committed optimum \(r_nV(\mu_h)\).

\subsection{Deterring deviations}\label{subsec:blocking}
Suppose the seller offers a menu \(M\) different from the prescribed one.
The current buyer sees this menu and forms a belief
\(\nu\in\Delta(\Omega)\) about the state. He then chooses whether and
what to buy, and how to act, optimally under that belief. Later buyers do
not see \(M\); they see only his action. To deter the deviation, we must
choose the current buyer's belief and optimal response so that the seller's
current payment plus continuation revenue does not increase in any state.

A
\emph{response} specifies, possibly with randomization, whether each buyer type rejects and, if not, which item it selects, the action after a rejection, and the
action and the posterior after each signal. It is \emph{sequentially rational
under \(\nu\)} if every buyer type's choices are optimal given \(\nu\) and the
posteriors, and the posteriors satisfy condition (ii)(b) of
\Cref{def:PBE}. Given a response, let \(P\) and \(a\)
denote the buyer's payment and action, and let \(\E_\omega\) denote the
expectation over the buyer's type, the signal drawn in state \(\omega\), and the
response.

\begin{lemma}\label{lem:blocking}
Let \(c\in[0,\thetabar]\) and \(\lambda\in\Delta(A)\). For every menu \(M\),
there are a belief \(\nu\) and a response to \(M\) that is sequentially
rational under \(\nu\) such that
\begin{equation}\label{eq:blocking}
 \E_\omega[P+c\,d_a(\omega)]\le\Gamma(c)\,d_\lambda(\omega)
 \qquad\text{for every }\omega\in\Omega.
\end{equation}
\end{lemma}

To apply the lemma at a history \(h\) with \(n\) buyers remaining, set
\(c=\delta r_{n-1}\) and \(\lambda=\lambda_h\).
By \Cref{lem:statewise} and \eqref{eq:domination}, \(c\,d_a(\omega)\)
is an upper bound on discounted continuation revenue after action \(a\)
under the prescribed policy. The right side of \eqref{eq:blocking} is
\(r_nd_h(\omega)\), the equilibrium revenue. Thus the inequality bounds
the gain from changing the current offer while following the prescribed
policy thereafter.

Two observations deliver the lemma. First, for every belief
\(\nu\) and every optimal response to \(M\) under \(\nu\),
\begin{equation}\label{eq:average-blocking}
 \sum_\omega\nu(\omega)\,\E_\omega[P+c\,d_a(\omega)]
 \le\Gamma(c)V(\nu)\le\Gamma(c)\sum_\omega\nu(\omega)d_\lambda(\omega).
\end{equation}
The first inequality is \Cref{prop:one-period} at belief \(\nu\), because
the buyer's optimal responses to \(M\) define a one-period mechanism
that satisfies \IC{} and \IR{}. The second holds because \(U(\nu)\ge\E_\nu[u(\lambda,\omega)]\).
This average bound alone does not rule out a profitable deviation in some
states. The second observation closes that gap. A fixed-point argument,
as in the proof of Theorem~2 of \textcite{KoesslerSkreta2023}, jointly
selects a belief and an optimal response to it. The belief assigns
probability only to states with the largest excess of the left side of
\eqref{eq:blocking} over its right side, that is, the states with the largest upper bound on
the seller's revenue gain. The largest excess then equals its
\(\nu\)-average, which is nonpositive by \eqref{eq:average-blocking}.
Hence \eqref{eq:blocking} holds in every state, including those to which
this belief assigns zero probability. The proof also makes the response sequentially
rational after signals of zero probability under \(\nu\). An ex ante optimal plan may prescribe a poor action after such a signal.
Replacing it by a lottery that is at least as
good as that action in every state in which the signal can occur and is
optimal under some belief concentrated on these states cannot raise the
left side of \eqref{eq:blocking}.

\begin{proposition}\label{prop:existence}
There is a PBE with revenue \(r_TV(\mu_1)\) in which every seller type offers
the item \(x_h^*\) at every public history \(h\).
\end{proposition}

To construct it, combine the policy of \Cref{subsec:candidate} with
\Cref{lem:blocking} after other menus, using \(c=\delta r_{n-1}\) and
\(\lambda=\lambda_h\). The statewise revenue bound rules out every
continuation deviation. This equilibrium is pooling and uses the optimal
committed cutoffs with state-contingent fees.

\subsection{Revenue in every equilibrium}\label{subsec:every-pbe}
\begin{theorem}\label{thm:no-commitment}
In every PBE of the offer game, the seller's expected revenue equals the
maximal committed revenue \(r_TV(\mu_1)\).
\end{theorem}

No equilibrium does better, because a committed mediator can simulate any
equilibrium, including what the buyer learns from the offer. No equilibrium
does worse, because the seller has a revenue guarantee against any
sequentially rational buyer responses. She can offer one full-revelation item
for each reference action, charging in proportion to its decision loss and
subtracting a small subsidy. Buyers choose a reference that is optimal under
their belief after the menu, and the subsidy makes buying strictly
preferable to rejecting even when they believe information has no value.
Repeating these menus until the first purchase gives a limiting statewise
revenue lower bound. Its prior average cannot exceed the committed optimum,
so the bound must bind in every state.

The proof thus pins down revenue in each state, not only on average. In
every PBE, the seller's initial expected discounted revenue conditional on
state \(\omega\) is \(r_Td_\lambda(\omega)\) for some lottery \(\lambda\)
optimal under \(\mu_1\). Equilibrium prices can therefore differ from the
committed ones, and an optimal committed posted price need not be an
equilibrium. The following example shows how this happens.

\begin{example}[A fixed price can fail]\label{ex:fixed-price}
In the binary example with \(T=1\), \(m_1=3/5\), and uniform types,
investment is the unique uninformed optimal action. Its decision loss is
one in the bad state and zero in the good state. Since \(r_1=1/4\),
every PBE gives the seller revenue
\(1/4\) in the bad state and zero in the good state.

An optimal committed mechanism instead posts the price \(1/5\) for full
information. Pooling on this offer gives a sale probability of \(1/2\)
and revenue \(1/10\) in each state, so it cannot be part of a PBE.
The equilibrium of \Cref{prop:existence} charges \(1/2\) in the bad
state and nothing in the good state, delivering the required statewise
revenues and the same prior mean \(1/10\).
\end{example}

\section{Conclusion}\label{sec:conclusion}
When buyers learn from earlier buyers' actions, selling information today can reduce demand tomorrow. We find that the seller protects future demand by limiting access rather than by degrading information. The reason is that later buyers can imitate an informed buyer's action, so the information value sold today equals, in expectation, the loss of information value left for later buyers, whatever experiment the seller uses. The value left for later buyers thus works like a stock that each sale uses up, and information sells like one indivisible good. The optimal committed mechanism sells full information at a posted price that depends only on publicly observed actions, and its revenue equals the initial value of information times the revenue from selling one good.

Information differs from a good in two ways, and neither changes revenue. First, a purchase can leave no trace, so the seller may sell the same information many times. Making purchases public leaves at most one sale at a positive price, as with a good, and does not change revenue. Second, the seller knows the state when she makes each offer. Without commitment to future offers, every perfect Bayesian equilibrium still yields the committed revenue. Only the form of fees changes. In every equilibrium, revenue in each state is proportional to the decision loss that information avoids in that state, so the seller earns only in states where her information changes the buyer's decision. An optimal fixed price therefore need not be an equilibrium.

The optimal policy is inefficient. Whenever information has positive value, the price excludes some buyers who would benefit from it. The analysis also relies on a common ranking of actions, so that an action optimal for one buyer is worth imitating for another. If rankings differ, learning from an action need not be worth as much as the information behind it, and partial disclosure may be optimal, as in \textcite[20--21]{Lee2026}. The results without commitment rely on enforcing the promised experiment and fee within each transaction. The equilibrium uses only nonnegative fees, but the guarantee for every equilibrium uses small subsidies in deviation menus. Finally, buyers are short-lived and decide in a fixed order. Letting buyers choose when to buy would add strategic waiting, which the model abstracts from.

\appendix
\section{Proofs for Section~\ref*{sec:commitment}: one period}\label{app:static}
\paragraph{Setting.} Earlier reports \(\hat\theta^t\) take values in
\(\Theta^{t-1}\) and earlier signals \(s^t\) in \(S^{t-1}\), and mechanisms
are Borel measurable in the reports. The message, signal, and record spaces
of the general mechanisms below are standard Borel. Payments are integrable
under every strategy of the current buyer at each positive-probability public
history, and \(\E[\sum_t\delta^{t-1}|P_t|]<\infty\) under optimal play.
Conditional expectations do not increase expected absolute values, so
averaging payments as below preserves this condition.

\paragraph{General mechanisms.} The original mechanism may use the full private record,
send state-dependent messages before reports, and allow multiple rounds. Fix
optimal buyer strategies in that mechanism. For each \(h_t\) of positive probability and report \(\theta'\), draw
the state and prior record conditional on \(h_t\), and run the strategy of type
\(\theta'\) through its terminal action. The report is an input, not an event
conditioned on in the type distribution. Recommend the simulated action and
charge its conditional mean payment under this law, setting the fee to zero
at null recommendations. The signal set is large enough since \(|S|\ge|A|\).

Averaging the optimality inequalities for the simulated terminal action makes
the recommendation optimal. For type zero choose a \(u\)-maximizing action;
this changes neither that type's payoff nor any aggregate outcome. Use the
tie-breaking rule that follows the recommendation. Any type can imitate the
reported strategy in the original mechanism and then use the same action rule.
Averaging the fee preserves its expectation, so truthful reporting with
obedience recovers the original payoff and \IC{} and \IR{} hold for all reports.

For \eqref{eq:direct}, take a regular conditional law of the full prior record
given the state, public history, and earlier reports and recommendations.
Integrate the simulation kernel with the current report fixed against this
same prior-record law for every report. Versions on null past records may
be chosen arbitrarily. Induction preserves the joint law of the state and
reduced history under truth and obedience, hence public beliefs and revenue.
At each positive-probability public history this also preserves the joint law
of the state and recommendation for each fixed report and thus preserves
the incentive comparisons.

\begin{proof}[Proof of \Cref{lem:envelope}]
Suppress \(t\) and let \(\ell(\theta)=\theta q(\theta)-p(\theta)\) be the
gain of type \(\theta\) over rejecting. By \IC,
\(\ell(\theta)\ge\ell(\theta')+(\theta-\theta')q(\theta')\) for all
\(\theta,\theta'\). Hence \(\ell\) is the supremum of affine functions with
slopes \(q(\theta')\), so it is convex, \(q\) is nondecreasing, and
\(q(\theta)\) is a subgradient of \(\ell\) at \(\theta\). Therefore
\(\ell(\theta)=\ell(0)+\int_0^\theta q(x)\,\dd x\), which is
\eqref{eq:envelope} because \(\ell(0)=-p(0)\), and \IR{} at \(\theta=0\)
gives \(p(0)\le0\). The buyer can ignore his signal and take an
action optimal under \(\mu\), so \(q\ge0\); and \(u(a,\omega)\le\ubar(\omega)\) gives
\(q\le V(\mu)\).
\end{proof}

\begin{proof}[Proof of \Cref{prop:one-period}]
Write \(V=V(\mu_t)\), \(q=q_t\), and \(p=p_t\). If \(V=0\), then \(q=0\)
and \(p=p(0)\le0\), so \eqref{eq:one-period} is at most \(0=V\Gamma(c)\),
which zero transfers attain. Let \(V>0\). For \(y\in[0,V)\), let
\(z(y)=\inf\{\theta:q(\theta)>y\}\), with \(z(y)=\thetabar\) if \(q\le y\)
everywhere. Because \(q\) is nondecreasing, \(\{\theta:q(\theta)>y\}\) is an
interval with left endpoint \(z(y)\). Its probability under the continuous
distribution \(F\) is therefore \(1-F(z(y))\), and
\(\int_0^\theta\1\{q(x)>y\}\,\dd x=(\theta-z(y))^+\). Writing \(q\) as the
integral of its level sets and using the envelope formula, we obtain, for
every \(\theta\),
\[
 q(\theta)=\int_0^V\1\{q(\theta)>y\}\,\dd y,\qquad
 p(\theta)=p(0)+\int_0^Vz(y)\1\{q(\theta)>y\}\,\dd y.
\]
The current mechanism is thus an average, over the levels \(y\), of posted
prices for full information with cutoffs \(z(y)\), together with a transfer
\(-p(0)\ge0\) to the buyer. Integrating with respect to \(F\) and using
\Cref{lem:accounting},
\[
 \int_\Theta p\,\dd F+c\,\E[V(\mu_{t+1})\mid h_t]
 =\int_0^V\bigl[z(y)(1-F(z(y)))+cF(z(y))\bigr]\,\dd y+p(0)
 \le V\Gamma(c).
\]
For an optimal cutoff \(z\) for \(c\), the posted price \(zV\) for full information gives
\(q=V\1\{\theta\ge z\}\), \(p=zV\1\{\theta\ge z\}\), and \(p(0)=0\).
This policy satisfies \IC{} and \IR{} and attains the bound.

\phantomsection\label{arg:cutoffs}
\emph{Cutoff and value properties.}
The objective is continuous on the compact set \(\Theta\) because \(F\)
is continuous, and it equals \(c+(z-c)(1-F(z))\). If \(c<\thetabar\), then
\(F(z)<1\) for \(z<\thetabar\), so the objective exceeds \(c\) on the
nonempty interval \((c,\thetabar)\), and it is at most \(c\) for \(z\le c\)
and for \(z=\thetabar\).
For each \(z\),
the objective is nondecreasing in \(c\) with slope \(F(z)\in[0,1]\), which
gives monotonicity and the Lipschitz bound. The objective is a convex
combination of \(z\) and \(c\), so \(\Gamma(c)\in[0,\thetabar]\) for
\(c\in[0,\thetabar]\).
If \(c<\thetabar\), the objective is strictly below \(\thetabar\) at
\(z<\thetabar\), and equals \(c\) at \(z=\thetabar\), so
\(\Gamma(c)<\thetabar\). The recursion therefore gives
\(0<r_n<\thetabar\) for every finite \(n\ge1\). In the infinite horizon,
\(\delta r_\infty<\thetabar\) and
\(r_\infty=\Gamma(\delta r_\infty)\in(0,\thetabar)\).
Consequently \(z_n>\delta r_{n-1}\) for every \(n\ge1\), including
\(n=\infty\).
\end{proof}

\Needspace{8\baselineskip}
\section{Proofs for Section~\ref*{sec:commitment}: dynamics}\label{app:dynamic}
\begin{proof}[Proof of \Cref{thm:commitment}]
For \(\delta<1\), the map \(r\mapsto\Gamma(\delta r)\) is a contraction
on \([0,\thetabar]\) with modulus \(\delta\), so \(r_n\to r_\infty\).
Let \(\bar V=\max_{\mu\in\Delta(\Omega)}V(\mu)<\infty\).

Fix a mechanism that satisfies \IC{} and \IR{}. Inequality
\eqref{eq:reduction} holds at every public history of positive probability.
Multiplying by \(\delta^{t-1}\), taking expectations, and summing gives
\[
 \E\Bigl[\sum_{t=1}^{N}\delta^{t-1}P_t\Bigr]
 +\delta^N r_{n_{N+1}}\E[V(\mu_{N+1})]
 \le r_TV(\mu_1)
\]
for every finite \(N\le T\), with \(n_{T+1}=0\) when \(T<\infty\).
For a finite horizon, take \(N=T\) and use \(r_0=0\).
For an infinite horizon, the second term is bounded by
\(\delta^N\thetabar\bar V\) and vanishes; payment integrability allows
the first term to converge to total expected revenue.

Under the posted-price policy of part (b), \Cref{prop:one-period} makes
each one-period inequality an equality. Payments lie in
\([0,\thetabar\bar V]\), so they are integrable, and the same
summation and limit give revenue \(r_TV(\mu_1)\). This proves (a) and (b).
The argument applies equally from any initial joint law of the state and
the seller's private record, with its state marginal replacing \(\mu_1\).
The fixed-point equation gives
\(r_\infty\ge z(1-F(z))+\delta r_\infty F(z)\) for every \(z\), with equality
at \(z_\infty\). Since \(1-\delta F(z)>0\), rearranging proves \eqref{eq:ratio}.
\end{proof}

\paragraph{The single-good comparison.} We show that \(r_n\) is the maximal
revenue from selling one indivisible good to \(n\) short-lived buyers, as
described after \Cref{thm:commitment}. A buyer of value \(\theta\) obtains
\(\theta x-P\), where \(x\in\{0,1\}\) indicates whether he receives the
good, and may decline for a payoff of zero. Whether the good is still
available is public, trading stops after the sale, and payments satisfy the
integrability condition of \Cref{app:static}. Let \(I_t\) indicate that the
good remains unsold. At a history where \(I_t=1\), the envelope argument gives a nondecreasing
allocation rule \(x\in[0,1]\) and expected payment
\(p(\theta)=p(0)+\theta x(\theta)-\int_0^\theta x(v)\,\dd v\), with \(p(0)\le0\).
Writing \(c=\delta r_{n_t-1}\), the argument of \Cref{prop:one-period}
with \(V=1\) yields
\[
 \E[P_t+cI_{t+1}\mid h_t]
 =c+\int_\Theta[p(\theta)-cx(\theta)]\,\dd F(\theta)
 \le\Gamma(c)=r_{n_t}.
\]
When \(I_t=0\), payments and subsequent allocations are zero.
Thus the same one-period bound holds with \(V(\mu_t)\) replaced by \(I_t\).
The discounted summation in the proof of \Cref{thm:commitment}, with
\(T=n\), proves the revenue upper bound \(r_n\) for either horizon, since
\(0\le I_t\le1\). Posting \(z_{n_t}\) while the good is unsold attains
equality in every period and therefore attains this bound.

\Needspace{10\baselineskip}
\begin{proof}[Proof of \Cref{prop:disclosure}]
When records are disclosed, public histories may form a continuum.
Statements made in \Cref{subsec:disclosure} at every public history of
positive probability are then required at almost every public history, and
in the definition of optimal buyer strategies the exceptional set of
histories must be common to all types.

We first show that \Cref{lem:accounting} continues to hold with the
enlarged public histories. Work directly with an arbitrary general committed mechanism and optimal buyer strategies, and fix a public history at which those strategies are optimal for every type. For every \(b\in A\), optimality of the realized action gives
\[
 \E[u(a_t,\omega)-u(b,\omega)\mid h_t,\theta_t,s_t,a_t]\ge0
 \quad\text{almost surely}.
\]
Type zero has probability zero. By \eqref{eq:disclosure}, the inequality still holds after conditioning additionally on \(D_t\). Taking conditional expectations given \((h_t,a_t,D_t)\) shows that \(a_t\) is optimal under the next public belief. Consequently,
\[
 \E[U(\mu_{t+1})\mid h_t]=\E[u(a_t,\omega)\mid h_t]
 =U(\mu_t)+Q_t,
\]
Here \(q_t(\theta)=\E_t^\theta[u(a_t,\omega)]-U(\mu_t)\) and \(Q_t=\int q_t\,\dd F\), where \(\E_t^\theta\) uses the law conditional on \(h_t\) with the current buyer's strategy fixed at the strategy prescribed for type \(\theta\). The martingale property of beliefs then gives \eqref{eq:accounting}, as in the proof of \Cref{lem:accounting}.

For (a) and (b), the revenue bound does not require compressing the mechanism's observations before applying the disclosure rule. Without changing any induced outcome, choose a \(u\)-optimal terminal action also for type zero; this changes outcomes only with probability zero. A buyer can imitate the entire strategy of any other type, including its action choice. With \(p_t(\theta)=\E_t^\theta[P_t]\), this gives the same incentive inequalities as in the proof of \Cref{lem:envelope}. Rejecting at the outset gives participation, and optimal action choice gives \(0\le q_t\le V(\mu_t)\). Thus the envelope formula and the mixture-of-cutoffs bound in \Cref{prop:one-period} apply directly. The summation argument in the proof of \Cref{thm:commitment} yields the upper bound \(r_TV(\mu_1)\), including in the infinite horizon under the stated integrability conditions. The full-information posted-price policy remains feasible and attains equality: at each public history it has \(q_t(\theta)=V(\mu_t)\1\{\theta\ge z_{n_t}\}\) and \(p_t(\theta)=z_{n_t}q_t(\theta)\). Hence (a) and (b) hold.

For (c), suppose a purchase is public. Under this policy, a purchaser learns the state and takes an action optimal in it. Conditional on a purchase and action \(a_t\), the posterior is therefore supported on states in which \(a_t\) is optimal, even after observing the rest of the record. The action \(a_t\) is therefore optimal in every state of that support, and \(V(\mu_{t+1})=0\). Equation \eqref{eq:accounting} and nonnegativity imply that information value remains zero almost surely thereafter. All later posted prices are zero.
\end{proof}

\Needspace{10\baselineskip}
\section{Proofs for Section~\ref*{sec:no-commitment}}\label{app:no-commitment}
\paragraph{Setting.} The seller's private histories take values in standard
Borel spaces, strategies and beliefs are Borel measurable kernels, and
Bayes' rule refers to regular conditional laws. Let \(\|M\|\) be the largest
absolute fee in a menu \(M\). The \emph{fee condition} on seller
strategies requires \(\E[\sum_{i=0}^{T-t}\delta^i\|M_{t+i}\|]<\infty\) at
every period-\(t\) seller information set. In (ii)(a) of \Cref{def:PBE}, the
conditional law is a regular conditional law under the distribution induced
at \(h\), including when \(h\) has zero probability.

\paragraph{Measurable choices.} Two standard facts ensure that the objects
chosen pointwise below can be chosen measurably. Let \(\mathsf X\) be a
Borel subset of a compact metric space.
\begin{enumerate}[label=(\alph*)]
\item\label{arg:selection-a} If \(\mathsf K\) is compact metric and
\(\Phi\subseteq\mathsf X\times\mathsf K\) is closed with nonempty sections
\(\Phi(x)\), there is a Borel map \(\phi:\mathsf X\to\mathsf K\) with
\(\phi(x)\in\Phi(x)\) for every \(x\). Since \(\Phi\) is closed and
\(\mathsf K\) is compact, \(x\mapsto\Phi(x)\) is weakly measurable, and the
Kuratowski--Ryll-Nardzewski theorem
\parencite[Theorem~18.13]{AliprantisBorder2006} applies.
\item\label{arg:selection-c} If \(\mathsf Y\) and \(\mathsf Z\) are compact
metric and \(\varrho_x\) is a Borel kernel from \(\mathsf X\) to
\(\mathsf Y\times\mathsf Z\), there is a Borel kernel \(\Lambda\) from
\(\mathsf X\times\mathsf Y\) to \(\mathsf Z\) with
\(\varrho_x(\dd y,\dd z)=\varrho_x(\dd y\times\mathsf Z)\,\Lambda(x,y,\dd z)\).
To construct it, condition \(\varrho_x\) on the cells of increasingly fine
finite partitions of \(\mathsf Y\); by the martingale convergence theorem,
the resulting conditional laws converge weakly for almost every \(y\), and
the limit, with a fixed default where it fails to exist, is Borel in
\((x,y)\).
\end{enumerate}

\subsection{Proof of Lemma~\ref*{lem:blocking}}
\begin{proof}[Proof of \Cref{lem:blocking}]
\phantomsection\label{arg:domination}
\emph{Undominated references.}
Let \(E\subseteq\Omega\) be nonempty and \(\gamma\in\Delta(A)\). There exist
\(\hat\gamma\in\Delta(A)\) and \(\hat\nu\in\Delta(E)\) such that
\(u(\hat\gamma,\omega)\ge u(\gamma,\omega)\) for every \(\omega\in E\) and
\(\hat\gamma\in\arg\max_{\gamma'\in\Delta(A)}\E_{\hat\nu}[u(\gamma',\omega)]\).
Consider the linear program of maximizing \(\sum_{\omega\in E}u(\gamma',\omega)\)
over \(\gamma'\in\Delta(A)\) subject to \(u(\gamma',\omega)\ge u(\gamma,\omega)\)
for \(\omega\in E\). It is feasible and bounded. By linear programming
duality, there are multipliers \(y_\omega\ge0\) such that an optimal
solution \(\hat\gamma\) maximizes \(\sum_{\omega\in E}(1+y_\omega)u(\gamma',\omega)\)
over \(\Delta(A)\). Let \(\hat\nu\) be proportional to \(1+y_\omega\) on
\(E\). The triples \((\gamma,\hat\gamma,\hat\nu)\) with the two
properties form a closed set with nonempty sections, so by
fact~\ref{arg:selection-a} the pair can be chosen measurably in \(\gamma\).

\emph{The deterrence bound.}
Fix \(c\), \(r=\Gamma(c)\), \(\lambda\), and \(M\). A \emph{plan} is either
a rejection followed by an action or an item followed by an action for each
signal; the set of plans
\(\mathcal B_M=(\{\mathsf R\}\times A)\sqcup(M\times A^S)\) is compact. In
state \(\omega\), a plan \(b\) gives type \(\theta\) the payoff
\(w_\omega(\theta,b)\), equal to \(\theta u(a,\omega)\) for \(b=(\mathsf R,a)\)
and to \(\sum_s\pi(s\mid\omega)[\theta u(a_s,\omega)-\tau(s)]\) for
\(b=((\pi,\tau),(a_s)_s)\), and gives the seller the proxy payoff
\(\psi_\omega(b)\), equal to \(c\,d_a(\omega)\) and to
\(\sum_s\pi(s\mid\omega)[\tau(s)+c\,d_{a_s}(\omega)]\),
respectively. Both are continuous. An aggregate response is a probability
measure \(\rho\) on \(\Theta\times\mathcal B_M\) whose marginal on
\(\Theta\) is \(F\); these measures form a compact convex set
\(\mathcal Q_M\). Let \(\Psi_\omega(\rho)=\int\psi_\omega\,\dd\rho\),
\(\bar w_\omega(\rho)=\int w_\omega\,\dd\rho\), and
\(e_\omega(\rho)=\Psi_\omega(\rho)-rd_\lambda(\omega)\).

\emph{Step 1: the average bound.} Say that \(\rho\) is optimal under \(\nu\)
if, for \(F\)-almost every \(\theta\), its conditional law given \(\theta\)
is concentrated on \(\arg\max_b\sum_\omega\nu(\omega)w_\omega(\theta,b)\).
Then \(\sum_\omega\nu(\omega)\Psi_\omega(\rho)\le rV(\nu)\le
r\sum_\omega\nu(\omega)d_\lambda(\omega)\). To see this, choose a version of
the conditional plan kernel that is optimal for every type by replacing it
on an \(F\)-null set. At type zero choose a payoff-optimal plan whose
terminal actions also maximize \(u\) at rejection and at positive-likelihood
signals. This is possible because type zero is indifferent over actions.
These changes leave the aggregate proxy payoffs unchanged.

For each specified report \(\theta'\), draw and run a plan from that kernel,
use its terminal action as a recommendation, and charge the mean payment
conditional on the recommendation under \(\nu\) for that report. A recommended
action is optimal under the pooled posterior, since it was optimal before
pooling. Imitating a reported type's plan and then acting on its recommendation
is feasible for any type in the original menu; the averaged fee preserves
the expected payment. The resulting one-period mechanism therefore satisfies
\IC{} and \IR{} for every report and has the same average proxy payoff. That
payoff equals \eqref{eq:one-period} at \(\nu\), so
\Cref{prop:one-period} gives the first inequality. The second follows from
\(U(\nu)\ge\E_\nu[u(\lambda,\omega)]\).

\emph{Step 2: the fixed point.} The map
\(\rho\mapsto(\Psi_\omega(\rho),\bar w_\omega(\rho))_{\omega\in\Omega}\) is
affine and continuous, so its image \(\mathcal K\subset\mathbb R^{2|\Omega|}\)
is compact and convex. As in the proof of Theorem~2 of
\textcite{KoesslerSkreta2023}, introduce a fictitious state player: for
\(\nu\in\Delta(\Omega)\) and \(k=(\Psi,\bar w)\in\mathcal K\), let the state
player choose
\(\arg\max_{\nu'}\sum_\omega\nu'(\omega)[\Psi_\omega-rd_\lambda(\omega)]\) and
the buyer choose
\(\arg\max_{k'\in\mathcal K}\sum_\omega\nu(\omega)\bar w'_\omega\).
Both correspondences are nonempty, convex-valued, and upper hemicontinuous,
so Kakutani's theorem \parencite{Kakutani1941} yields a fixed point
\((\nu,k)\). Lift \(k\) to some \(\rho\in\mathcal Q_M\). Because each type
has an optimal plan, chosen measurably by fact~\ref{arg:selection-a},
maximizing \(\sum_\omega\nu(\omega)\bar w_\omega(\rho)\) over
\(\mathcal Q_M\) is equivalent to optimality of \(\rho\) under \(\nu\). By Step 1,
\(\max_\omega e_\omega(\rho)=\sum_\omega\nu(\omega)e_\omega(\rho)\le0\).

\emph{Step 3: sequential rationality.} Repair the plans on an \(F\)-null set
as in Step 1. For every item and positive-likelihood signal, use the Bayesian
posterior. Keep the optimal actions of selected plans, and choose a
\(u\)-maximizer in a fixed order whenever one is not prescribed.

At a signal \(s\) of zero likelihood under \(\nu\) for item \(x=(\pi,\tau)\),
let \(\bar\gamma_{x,s}\) be the conditional lottery of planned actions given
selection of \(x\) (fact~\ref{arg:selection-c}), with a default where this law
is not pinned down. If \(E_{x,s}=\{\omega:\pi(s\mid\omega)>0\}\) is nonempty,
use the lottery and belief from the \hyperref[arg:domination]{domination argument}
for \(E_{x,s}\) and \(\bar\gamma_{x,s}\), for every type. Empty \(E_{x,s}\) means
the signal is impossible. Conditional on \(x\), the signal probability in
each state does not depend on type, so dominating this lottery weakly lowers
statewise proxy payoffs. The changes at zero likelihood do not change
payoffs under \(\nu\), including from items not selected. Thus the response
is sequentially rational, its posteriors satisfy (ii)(b) of \Cref{def:PBE},
and its proxy payoffs are at most \(\Psi_\omega(\rho)\le rd_\lambda(\omega)\).

\emph{Step 4: measurability.} Menus with \(\|M\|\le k\) form a compact
metric space, the nonempty compact subsets of
\(\Delta(S)^\Omega\times[-k,k]^S\) with the Hausdorff metric, and their plans
lie in a fixed compact space. The conditions that \(\rho\) is supported on
plans for \(M\), that \(\rho\) is optimal under \(\nu\), and that
\(\max_\omega e_\omega(\rho)=\sum_\omega\nu(\omega)e_\omega(\rho)\) define a
closed set of \((M,\nu,\rho)\), because the buyer's maximal payoff under
\(\nu\) is continuous in \(M\). Its sections are nonempty by Step~2, so
fact~\ref{arg:selection-a} selects \((\nu,\rho)\) measurably in \(M\) on
each set \(\{\|M\|\le k\}\), and hence on all menus. The constructions in
Step~3 use finitely many Borel optimality conditions,
fact~\ref{arg:selection-c}, and \hyperref[arg:domination]{the domination argument}, so they are measurable in \(M\) as
well. Hence the assessment constructed in the proof of
\Cref{prop:existence} consists of measurable kernels.
\end{proof}

\Needspace{8\baselineskip}
\subsection{Proofs of the equilibrium results}
\begin{proof}[Proof of \Cref{lem:statewise}]
We first construct public beliefs and references over the countably many
public histories. At \(h_1\), choose any lottery \(\lambda_{h_1}\) optimal
under \(\mu_1\). At any \(h\) at which \(n\) buyers remain,
the policy induces the action distribution
\(K_h(a\mid\omega)=F(z_n)\lambda_h(a)+(1-F(z_n))\1\{a^*_\omega=a\}\), which does
not depend on the seller's private history. If
\(\sum_\omega\mu_h(\omega)K_h(a\mid\omega)>0\), let \(\mu_{(h,a)}\) be the
Bayesian update and \(\lambda_{(h,a)}=a\). The update mixes \(\mu_h\),
under which every action in the support of \(\lambda_h\) is optimal, with
beliefs concentrated on states where \(a^*_\omega=a\), so \(a\) is optimal
under \(\mu_{(h,a)}\), and \eqref{eq:domination} holds with equality.
Otherwise apply \hyperref[arg:domination]{the domination argument} with \(E=\Omega\) and \(\gamma=a\),
and let \(\lambda_{(h,a)}=\hat\gamma\) and \(\mu_{(h,a)}=\hat\nu\).

Fix a state \(\omega\). After a purchase, the buyer takes \(a^*_\omega\),
and \eqref{eq:domination} gives
\(d_{(h,a^*_\omega)}(\omega)\le d_{a^*_\omega}(\omega)=0\). After a rejection, which occurs only
if \(F(z_n)>0\), every action \(a\) in the support of \(\lambda_h\) has
positive probability, so \(\lambda_{(h,a)}=a\) and the expected next loss is
\(\sum_a\lambda_h(a)d_a(\omega)=d_h(\omega)\). With \(n\)
buyers remaining, induction on \(n\) gives the continuation revenue
\((1-F(z_n))z_nd_h(\omega)+\delta F(z_n)r_{n-1}d_h(\omega)=r_nd_h(\omega)\).
In the infinite horizon, \(r_\infty d_h(\omega)\) satisfies the same
one-step identity and is bounded by \(\thetabar\bar d\), where
\(\bar d=\max_{a,\omega}d_a(\omega)\). Iterating the identity
\(N\) times and letting \(N\to\infty\) shows that it equals the expected
discounted revenue. Neither the fees nor the buyers' behavior depends on
the seller's private history.
\end{proof}

\begin{proof}[Proof of \Cref{prop:existence}]
Public beliefs about the state and references are those of the proof
of \Cref{lem:statewise}. Let \(\eta_h\) be the public belief about the
seller's type at \(h\). After an action of positive probability, it is the
Bayesian update; after an action of zero probability, it pairs
\(\mu_{(h,a)}\) with the private history in which every previous buyer
rejected, which is possible in every state. Every seller type offers
\(M_h^*=\{x_h^*\}\), so the buyer's belief after \(M_h^*\) is \(\eta_h\), and
after the signal that reveals \(\omega\) his posterior is the point mass on
\(\omega\), even if \(\mu_h(\omega)=0\). After any other menu, the buyer
holds the state belief of \Cref{lem:blocking}, with \(\lambda=\lambda_h\)
and \(c=\delta r_{n-1}\) when \(n\) buyers remain, paired in the same way
with that private history, and follows the response of that lemma. These
beliefs satisfy (ii) of \Cref{def:PBE}.

Buyers are sequentially rational: at \(M_h^*\), the expected fee is
\(z_nV(\mu_h)\) and the value of full information is \(\theta V(\mu_h)\), and
the actions \(a^*_\omega\) and those in the support of \(\lambda_h\) are
optimal; after other menus, \Cref{lem:blocking} applies. For the seller, fix
an information set with state \(\omega\), any private history, and public
history \(h\) with \(n\) buyers remaining, and let \(J(h,\omega)\) denote
the statewise revenue of \Cref{lem:statewise}. For any menu \(M\),
\eqref{eq:domination}, which holds for actions of positive and zero
probability alike, and \Cref{lem:blocking} with \(c=\delta r_{n-1}\) give
\[
 \E_\omega[P+\delta J((h,a),\omega)]
 \le\E_\omega[P+c\,d_a(\omega)]
 \le r_nd_h(\omega)=J(h,\omega),
\]
with equality at \(M_h^*\) by \Cref{lem:statewise}. The inequality holds for
every private history and, by measurability, for randomized menus. For an
arbitrary continuation strategy, applying this inequality period by period gives
\[
 \E_\omega\Bigl[\sum_{i=0}^{N-1}\delta^iP_{t+i}+\delta^NJ(h_{t+N},\omega)\Bigr]
 \le J(h_t,\omega)
\]
for every \(N\), where the expectations are finite by the integrability
requirement. In a finite horizon, \(J=0\) after the last period. In the infinite horizon, with \(c=\delta r_\infty\), we have
\(0\le J\le\thetabar\bar d\), so \(\delta^NJ\to0\), and the integrability requirement makes the tail of
payments vanish. Hence no deviation is profitable at any information set.
Averaging \(r_Td_{h_1}\) under \(\mu_1\) gives the revenue
\(r_TV(\mu_1)\).
\end{proof}

\begin{proof}[Proof of \Cref{thm:no-commitment}]
\emph{Upper bound.} Fix a PBE. A committed mediator can simulate it:
in each period, it draws the menu from the seller's strategy given the state
and her private history, shows it to the buyer, and executes the selected
item. By sequential rationality, the buyers' strategies are optimal in this
protocol. Rejecting before
seeing the menu yields \(\theta U(\mu_h)\le\theta\E[U(\mu_{h,M})]\), where
\(\mu_{h,M}\) is the buyer's state belief after menu \(M\), by convexity of
\(U\), so it is not better. Since \(|P_t|\le\|M_t\|\), the fee condition implies the
integrability condition of the commitment benchmark.
The argument for general mechanisms in \Cref{app:static} and
\Cref{thm:commitment} give the bound. (When \(\delta=0\), apply the argument
to the first period only.)

\emph{Lower bound.} Fix a PBE and \(\varepsilon>0\). With \(m\) periods left in a finite
deviation window, offer the menu of full-revelation items indexed by
\(a\in A\), in which item \(a\) charges \(z_m d_a(\omega)-\varepsilon\) when
it reveals state \(\omega\). Under any belief \(\nu\) after this menu,
the lowest expected fee is \(z_mV(\nu)-\varepsilon\), attained by
\(\nu\)-optimal reference actions. The gain from buying is
\((\theta-z_m)V(\nu)+\varepsilon\), so the purchase probability \(p\) is
at least \(1-F(z_m)\), including when \(V(\nu)=0\).
The distribution of chosen items, before their signals, is state-independent.
Let \(\lambda^{\mathrm{buy}}\) be the lottery over their reference actions conditional
on purchase. Current statewise revenue is
\(p z_m d_{\lambda^{\mathrm{buy}}}(\omega)-p\varepsilon\).

The seller repeats these menus until the first purchase, then offers only
zero-fee uninformative items; she also stops when the window ends. This
complete deviation satisfies the fee condition: nonzero fees are bounded by
\(\thetabar\bar d+\varepsilon\) and occur in finitely many periods.
The subsidy is paid only at the first purchase, so its total discounted
cost is at most \(\varepsilon\). Write \(D_m(h,\omega)\) for the remaining
revenue before purchase. We show by induction that, for some lottery
\(\lambda\) depending on \(m,h,\varepsilon\),
\(D_m(h,\omega)\ge r_m d_\lambda(\omega)-\varepsilon\) in every state.
The claim is immediate for \(m=0\). Conditional on rejection, the action
distribution is state-independent. Average the successor lotteries given
by induction under this distribution to obtain \(\lambda^{\mathrm{rej}}\) (arbitrary
if \(p=1\)). With \(c=\delta r_{m-1}\),
\[
 D_m(h,\omega)\ge pz_m d_{\lambda^{\mathrm{buy}}}(\omega)
 +(1-p)c\,d_{\lambda^{\mathrm{rej}}}(\omega)
 -\varepsilon\{p+\delta(1-p)\}.
\]
Since \(z_m>c\) and \(p\ge1-F(z_m)\),
\(K=pz_m+(1-p)c\ge r_m>0\). Set
\(\lambda=[pz_m\lambda^{\mathrm{buy}}+(1-p)c\lambda^{\mathrm{rej}}]/K\).
The two loss terms equal \(K d_\lambda\ge r_m d_\lambda\), and the error
is at most \(\varepsilon\), since \(p+\delta(1-p)\le1\), proving the induction. This argument
ignores earlier private seller histories, which buyers do not observe.

Let \(J(\omega)\) be the equilibrium's initial expected discounted revenue
conditional on \(\omega\). Set \(n_k=T\) if \(T<\infty\), and
\(n_k=k\) otherwise. Applying seller optimality to the \(n_k\)-period
deviation with \(\varepsilon_k=1/k\) gives a lottery
\(\lambda_k\in\Delta(A)\) such that
\[
 J(\omega)\ge r_{n_k}d_{\lambda_k}(\omega)-1/k
 \qquad\text{for every }\omega\in\Omega.
\]
By compactness, a subsequence of \((\lambda_k)_k\) converges to a lottery
\(\lambda\). Since \(r_{n_k}\to r_T\), we have
\(J(\omega)\ge r_Td_\lambda(\omega)\) in every state. The upper bound gives
\[
 r_TV(\mu_1)\ge\E_{\mu_1}[J]
 \ge r_T\E_{\mu_1}[d_\lambda]\ge r_TV(\mu_1).
\]
All inequalities are equalities, so \(\E_{\mu_1}[J]=r_TV(\mu_1)\). Since
\(r_T>0\), the lottery \(\lambda\) is optimal under \(\mu_1\); since
\(\mu_1\) has full support, \(J(\omega)=r_Td_\lambda(\omega)\) in every
state.
\end{proof}

\printbibliography[title={References}]
\end{document}